\documentclass[12pt,twoside,a4paper]{irs}
\usepackage{epsf,exscale,times}
\usepackage[english]{babel}
\usepackage{graphicx}
\usepackage{amsmath}
\usepackage{fancyhdr}

\newcommand {\vsp}   {\vspace*}

\def\title#1{\vsp{-16mm}\begin{center}\Large\bf{#1}\end{center}\vsp{0mm}}
\def\author#1{{\begin{center}\textbf{#1}\end{center}\vspace{-1mm}}}
\def\address#1{\vsp{-3mm}\begin{center}\baselineskip12pt\normalsize{#1}\end{center}\vsp{-1mm}}

\def\abstract#1{{\vspace{-5mm}
    \begin{center}
      \begin{minipage}{0.85\textwidth}
        \noindent\bf \textit{Abstract:}
        \small\rm\emph{#1}
				\vsp{-0.5em}
      \end{minipage}
    \end{center}
}}

\def\authorsheadline=#1{\global\def\@authorsheadline{#1}}
\global\def\@authorsheadline{}

\def\TeX{T\kern-.1667em\lower.5ex\hbox{E}\kern-.125emX}

\def\LaTeXG{{\rm L\kern-.36em\raise.3ex\hbox{\sc a}\kern-.15emT\kern-.1667em\lower.7ex\hbox{E}\kern-.125emX}}
\def\LaTeXK{{\it L\kern-.24em\raise.4ex\hbox{\scriptsize \it A}\kern-.20emT\kern-.1667em\lower.5ex\hbox{E}\kern-.125emX}}

\newcommand{\arxivnotice}{\fontsize{8}{11}\selectfont This work has been submitted for possible publication.\\ Copyright may be transferred without notice, after which this version may no longer be accessible.}
\def\review{0} %

\usepackage[T1]{fontenc}
\usepackage{blindtext}
\usepackage[utf8]{inputenc}
\usepackage[noadjust]{cite}
\usepackage[font=footnotesize]{caption}
\usepackage{flafter}
\usepackage{graphicx}
\usepackage{psfrag}
\usepackage{subfig}
\usepackage{amsmath,amssymb,amsthm,mathrsfs,amsfonts,dsfont}
\usepackage{color}
\usepackage[algoruled]{algorithm2e}
\usepackage{fixltx2e}
\usepackage{multirow}
\usepackage{multicol}

\usepackage{nohyperref}

\usepackage[normalem]{ulem}
\usepackage{acronym}
\usepackage[table,xcdraw]{xcolor}
\usepackage{accents}
\usepackage{mwe}
\usepackage{hhline}
\usepackage{trfsigns}
\usepackage{siunitx}
\usepackage{lscape}
\usepackage{wasysym}
\usepackage{bm}
\usepackage{xfrac} 
\usepackage{url}

\if\review1
\usepackage{todonotes}
\else
\usepackage[disable]{todonotes}
\fi

\makeatletter
\newcommand*\bigcdot{\mathpalette\bigcdot@{.5}}
\newcommand*\bigcdot@[2]{\mathbin{\vcenter{\hbox{\scalebox{#2}{$\m@th#1\bullet$}}}}}
\makeatother

\makeatletter
\renewcommand\thesection{\arabic{section}}
\renewcommand\thesubsection{\thesection.\arabic{subsection}}
\renewcommand\thesubsubsection{\thesubsection.\arabic{subsubsection}}
\renewcommand\@seccntformat[1]{\csname the#1\endcsname.\quad}
\makeatother

\newacro{3GPP}{3rd Generation Partnership Project}
\newacro{5G}{fifth generation}
\newacro{5G NR}{Fifth Generation New Radio}
\newacro{6G}{sixth generation}
\newacro{A/D}{analog-to-digital}
\newacro{AAL}{array aperture line}
\newacro{ABE}{analog back-end}
\newacro{ADC}{analog-to-digital converter}
\newacro{AFE}{analog front-end}
\newacro{AGC}{automatic gain control}
\newacro{AGV}{automatic guided vehicle}
\newacro{AM-AM}{amplitude-to-amplitude modulation}
\newacro{AM-PM}{amplitude-to-phase modulation}
\newacro{ARMA}{autoregressive moving-average}
\newacro{AWGN}{additive white Gaussian noise}
\newacro{B5G}{beyond \ac{5G}}
\newacro{BB}{baseband}
\newacro{BER}{bit error ratio}
\newacro{BPSK}{binary phase-shift keying}
\newacro{BP}{band-pass}
\newacro{BS}{base station}
\newacro{CDF}{cumulative distribution function}
\newacro{CDM}{code-division multiplexing}
\newacro{CFO}{carrier frequency offset}
\newacro{CFR}{channel frequency response}
\newacro{CIR}{channel impulse response}
\newacro{CoMP}{coordinated multipoint}
\newacro{CP}{cyclic prefix}
\newacro{CPE}{common phase error}
\newacro{CPO}{carrier phase offset}
\newacro{CRLB}{Cram\'er-Rao lower bound}
\newacro{CS}{chirp sequence}
\newacro{CSI}{channel state information}
\newacro{CW}{continuous wave}
\newacro{CZT}{chirp Z-transform}
\newacro{D/A}{digital-to-analog}
\newacro{DAC}{digital-to-analog converter}
\newacro{DDC}{digital down-conversion}
\newacro{DDS}{direct digital synthesis}
\newacro{DFRC}{dual-function radar-communication or dual-functional radar-communication}
\newacro{DFnT}{discrete Fresnel transform}
\newacro{DFT}{discrete Fourier transform}
\newacro{DL}{downlink}
\newacro{DMRS}{demodulation reference signal}
\newacro{DoA}{direction-of-arrival}
\newacro{DoD}{direction-of-departure}
\newacro{DPD}{digital pre-distortion}
\newacro{DUC}{digital up-conversion}
\newacro{ETSI}{European Telecommunications Standards Institute}
\newacro{EVM}{error vector magnitude}
\newacro{FDE}{frequency-domain equalization}
\newacro{FDM}{frequency-division multiplexing}
\newacro{FO}{frequency offset}
\newacro{FR1}{Frequency Range 1}
\newacro{FR2}{Frequency Range 2}
\newacro{gNB}{gNodeB}
\newacro{GNSS}{Global Navigation Satellite System}
\newacro{HP}{high-pass}
\newacro{IBFD}{in-band full duplex}
\newacro{ICI}{intercarrier interference}
\newacro{IDFT}{inverse discrete Fourier transform}
\newacro{IDFnT}{inverse discrete Fresnel transform}
\newacro{IF}{intermediate frequency}
\newacro{IHE}{Institute of Radio Frequency Engineering and Electronics}
\newacro{I/Q}{in-phase/quadrature}
\newacro{IBO}{input back-off}
\newacro{IP1dB}{input-referred 1-dB compression point}
\newacro{ISAC}{integrated sensing and communication}
\newacro{ISI}{intersymbol interference}
\newacro{ISLR}{integrated-sidelobe level ratio}
\newacro{IoT}{Internet of Things}
\newacro{JCAS}{joint communication and sensing}
\newacro{KIT}{Karlsruhe Institute of Technology}
\newacro{KPI}{key performance indicator}
\newacro{LDPC}{low-density parity-check}
\newacro{LFSR}{linear-feedback shift register}
\newacro{LNA}{low-noise amplifier}
\newacro{LO}{local oscillator}
\newacro{LoS}{line-of-sight}
\newacro{LP}{low-pass}
\newacro{LS}{least squares}
\newacro{mmWave}{milimeter wave}
\newacro{MIMO}{multiple-input multiple-output}
\newacro{MLE}{maximum likelihood estimator}
\newacro{MLS}{maximum-length sequence}
\newacro{MRC}{maximal-ratio combining}
\newacro{MUSIC}{multiple signal classification}
\newacro{NAF}{normalized angular frequency}
\newacro{NB}{narrowband}
\newacro{NLoS}{non-line-of-sight}
\newacro{NR}{new radio}
\newacro{OCDM}{orthogonal chirp-division multiplexing}
\newacro{OCXO}{oven-controlled crystal oscillator}
\newacro{OFDM}{orthogonal frequency-division multiplexing}
\newacro{OOB}{out-of-band}
\newacro{OTA}{over-the-air}
\newacro{P/S}{parallel-to-serial}
\newacro{PA}{power amplifier}
\newacro{PACF}{periodic autocorrelation function}
\newacro{PAPR}{peak-to-average power ratio}
\newacro{PCCF}{periodic cross-correlation function}
\newacro{PLC}{powerline communication}
\newacro{PLL}{phase-locked loop}
\newacro{ppb}{parts per billion}
\newacro{PMCW}{phase-modulated continuous wave}
\newacro{PMN}{perceptive mobile network}
\newacro{PN}{phase noise}
\newacro{PoC}{proof-of-concept}
\newacro{PPLR}{peak power loss ratio}
\newacro{PRBS}{pseudorandom binary sequence}
\newacro{PRS}{positioning reference signal}
\newacro{PSD}{power spectral density}
\newacro{PSF}{point spread function}
\newacro{PSLR}{peak-to-sidelobe level ratio}
\newacro{PTP}{Precision Time
Protocol}
\newacro{QPSK}{quadrature phase-shift keying}
\newacro{RadCom}{radar-communication}
\newacro{RCS}{radar cross section}
\newacro{RF}{radio-frequency}
\newacro{RFS}{random finite set}
\newacro{RIS}{reflective intelligent surface}
\newacro{RMS}{root mean square}
\newacro{RMSE}{root mean squared error}
\newacro{RX}{receiver}
\newacro{SC}[S\&C]{Schmidl \& Cox}
\newacro{SFO}{sampling frequency offset}
\newacro{SIC}{self-interference cancellation}
\newacro{SINR}{signal-to-interference-plus-noise ratio}
\newacro{SIR}{signal-to-interference ratio}
\newacro{SISO}{single-input single-output}
\newacro{SJ}{sampling jitter}
\newacro{SNR}{signal-to-noise ratio}
\newacro{SoC}{system-on-a-chip}
\newacro{SQNR}{signal-to-quantization-noise ratio}
\newacro{SSB}{synchronization signal block}
\newacro{STO}{symbol time offset}
\newacro{SyncE}{Synchronous Ethernet}
\newacro{S/P}{serial-to-parallel}
\newacro{T-GM}{telecom grandmaster}
\newacro{T-TSC}{telecom time slave clock}
\newacro{TDD}{time-division duplexing}
\newacro{TDE}{time-domain equalization}
\newacro{TDEV}{time deviation}
\newacro{TDM}{time-division multiplexing}
\newacro{TDR}{time-domain reflectometry}
\newacro{TITO}{tilt inference of time offset}
\newacro{TO}{time offset}
\newacro{ToF}{time of flight}
\newacro{TR}{technical report}
\newacro{TS}{technical specification}
\newacro{TX}{transmitter}
\newacro{UE}{user equipment}
\newacro{UL}{uplink}
\newacro{ULA}{uniform linear array}
\newacro{V2V}{vehicle-to-vehicle}
\newacro{ZF}{zero forcing}
\newacro{ZP}{zero padding}

\begin{document}

\fancypagestyle{firststyle}
{
   \fancyhf{}
   \fancyhead[C]{\arxivnotice}
   
   \rfoot{ \footnotesize {\thepage} }
}

\thispagestyle{firststyle}
\fancyhf{}
\renewcommand{\headrulewidth}{0pt}
\renewcommand{\footrulewidth}{1pt}
\renewcommand{\footskip}{50pt}

\pagestyle{fancy}
\fancyfoot[RO,LE]{ \footnotesize {\thepage} }
\fancyhead[C]{\arxivnotice}

\title{Reference-based Synchronization in Bistatic ISAC: Field Trials and Analysis for GNSS and PTP}
\vspace{-4.5mm}
\author{
Lucas Giroto$^{*}$, Artjom Grudnitsky$^{*}$, Marcus Henninger$^{*}$, Enrique T. R. Pinto$^{*,**}$, Tomasz Sztuka$^{***}$, Victoria Palhares$^{*}$, Junqing Guan$^{*}$, and Silvio Mandelli$^{*}$}
\vspace{-1.5mm}
\address{\fontsize{9.75pt}{11.5pt}\selectfont
    $^{*}$Nokia Bell Labs, Stuttgart, GERMANY, $^{**}$University of Oulu, Oulu, FINLAND, $^{***}$Nokia, Krakow, POLAND\\
    email: \{firstname.lastname\}@nokia-bell-labs.com, enrique.pinto@\{nokia.com, oulu.fi\}, tomasz.sztuka@nokia.com\\[2mm]
    }

\vspace{3mm}
\abstract{
Bistatic integrated sensing and communication (ISAC) in cellular networks can support the protection of critical infrastructure, e.g., by detecting unauthorized drones. Unlike monostatic sensing, it requires no full-duplex operation, but stable synchronization between base stations, which reference-based synchronization provides at the hardware level. This article analyzes reference-based synchronization in field trials with commercial base station hardware and clocks disciplined by the global navigation satellite system (GNSS) or the precision time protocol (PTP). The evaluation covers the inter- and intra-frame accuracy and stability of the bistatic range, Doppler shift, and phase of the line-of-sight path. The frequency synchronization achieves sub-Hz accuracy for all pairs. With PTP sources or properly placed GNSS receivers, the bistatic range biases are stable and correctable, and the range variation remains below \SI{10}{\meter} for at least \SI{3.5}{h}. The phase drifts by one carrier cycle within about \SI{0.6}{\second} for all pairs, which coherent processing of multiple frames should account for to mitigate performance losses.
}

{\renewcommand{\thefootnote}{}\footnotetext{The authors acknowledge the partial financial support by the Federal Ministry of Research, Technology and Space of Germany in the project SENSATION under grant number 16KIS2523K. Anthropic's Claude Opus 5.5 with Nokia's Enterprise license was used to assist with writing.}\vspace{-0.4cm}}

\section{Introduction}

Bistatic \ac{ISAC} in cellular networks can support the protection of critical infrastructure by detecting and tracking unauthorized drones. Unlike monostatic sensing, it requires no full-duplex operation~\cite{barneto2019} and can detect targets with weak backscattering toward the transmitter~\cite{griffiths2003}. However, it requires stable time and frequency synchronization between the \acp{gNB}, as clock mismatches cause biases and distortions in the sensing parameters~\cite[Sec.~3.3]{giroto2026diss}, e.g., in multi-\ac{gNB} sensing~\cite{thomae2026}. Coherent processing of multiple frames, e.g., for angular sensing over consecutive periodograms~\cite{felix2026} or drone detection~\cite{pinto2026}, additionally benefits from a stable phase between the \acp{gNB}.

Over-the-air synchronization based on a reference path~\cite[Sec.~3.3]{giroto2026diss} requires no dedicated infrastructure, but adds overhead and processing requirements to the \ac{ISAC} system. Reference-based synchronization, i.e., disciplining the clock of each \ac{gNB} by \ac{GNSS} or \ac{PTP}~\cite{ieee1588v2}, synchronizes the \acp{gNB} at the hardware level, without additional effort from the \ac{ISAC} system. It has, however, its own limitations, as \ac{GNSS} is vulnerable to jamming, spoofing, outages, and multipath, while \ac{PTP} requires a timing-capable transport network. Focusing on the accuracy and stability of reference-based synchronization, this article presents field trials with \ac{GNSS}- and \ac{PTP}-based synchronization and analyzes the resulting inter- and intra-frame accuracy and stability of the bistatic range, Doppler shift, and phase.

\section{System Model and Effects of Clock Mismatch}
\label{sec:model}

\begin{figure}[!t]
    \centering
    \includegraphics[width=8.5cm]{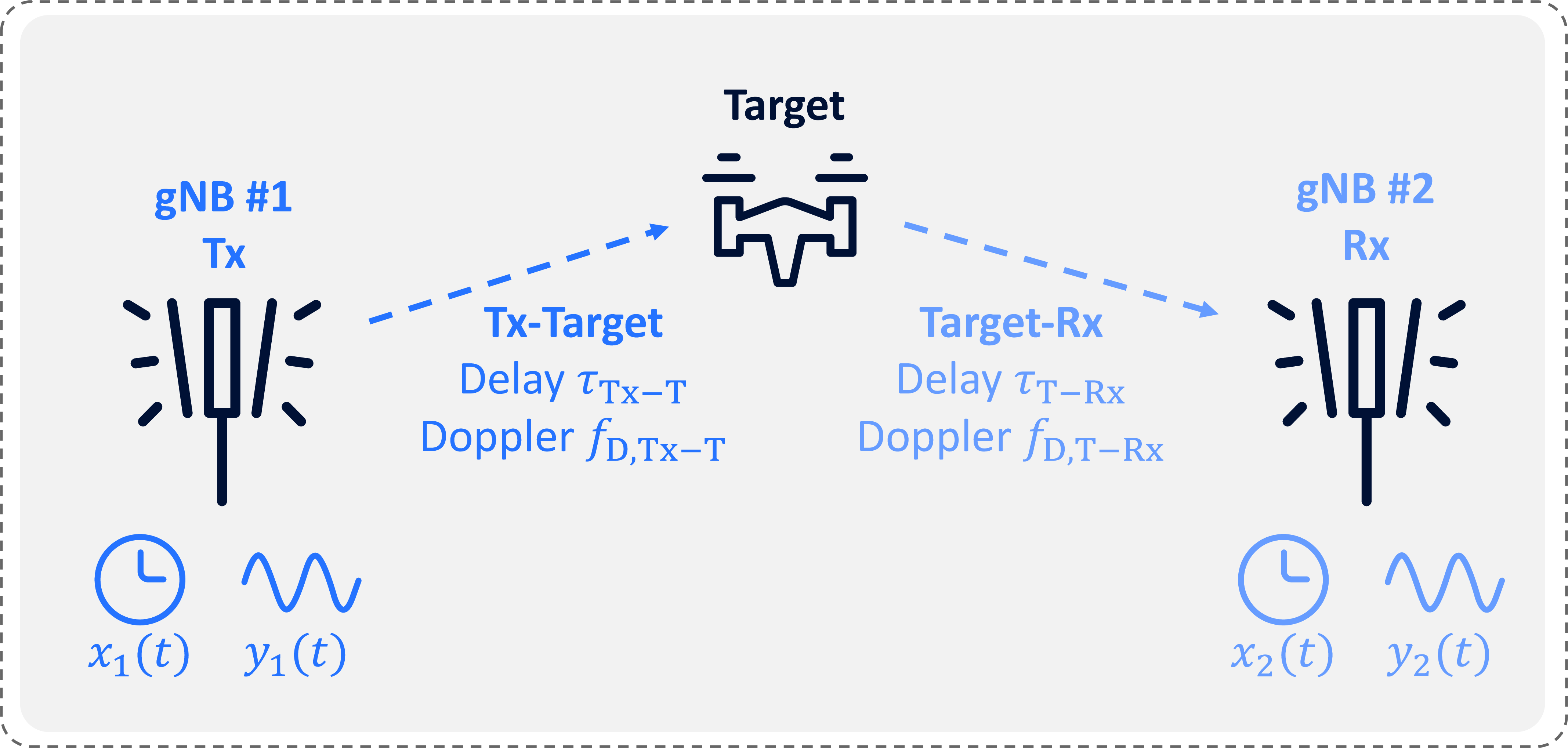}
    \caption{Bistatic sensing between gNBs \#1 (transmitter) and \#2 (receiver) with independent, imperfect clocks with time errors $x_1(t)$, $x_2(t)$ and fractional frequency errors $y_1(t)$, $y_2(t)$.}
    \label{fig:scenario}
    \vspace{-0.25cm}
\end{figure}

In the considered system, \ac{gNB}~\#1 transmits and \ac{gNB}~\#2 receives an \ac{OFDM} waveform with $N$ subcarriers, $M$ \ac{OFDM} symbols per frame, bandwidth $B$, subcarrier spacing $\Delta f=B/N$, and carrier frequency $f_\mathrm{c}$ according to a \ac{5G NR} numerology~\cite{3GPPTS38211}, as depicted in Fig.~\ref{fig:scenario}. Direct \ac{RF} sampling is assumed, i.e., the \acp{DAC} and \acp{ADC} operate directly at $f_\mathrm{c}$, as is common in \ac{FR1} deployments. At each \ac{gNB}, an \ac{OCXO} that serves as reference for the sampling \ac{PLL} is disciplined either by a \ac{GNSS} receiver via a $\SI{1}{PPS}$ (pulse per second) signal or by \ac{PTP}~\cite{ieee1588v2} via timestamped packets exchanged with a telecom grandmaster~\cite{thomae2026}. Following~\cite{itug810}, the clock of \ac{gNB}~\#$i$, $i\in\{1,2\}$, has a fractional frequency error $y_i(t)$ and a time error $x_i(t)=\int_0^t y_i(u)\,\mathrm{d}u$ w.r.t. the ideal timescale~$t$, both of which vary over time due to the wander of the disciplining reference. Due to the direct \ac{RF} sampling, \ac{gNB}~\#$i$ also exhibits a carrier frequency error $f_\mathrm{c}\,y_i(t)$, and the bistatic system experiences the differential errors $\Delta x(t)=x_1(t)-x_2(t)$ and $\Delta y(t)=y_1(t)-y_2(t)$.

\subsection{Inter-frame accuracy and stability}\label{subsec:long_term}

Assuming $\Delta x(t)$ and $\Delta y(t)$ to be constant within the frame $l\in\mathbb{Z}_{\geq0}$ starting at $t_{\mathrm{0},l}$, the estimated bistatic range and Doppler shift of a target are
\begin{equation}\label{eq:meas_range}
    \hat{R}(t_{\mathrm{0},l}) = c_0\left(\tau_\mathrm{Tx-T}+\tau_\mathrm{T-Rx}\right) - c_0\Delta x(t_{\mathrm{0},l}),\quad
    \hat{f}_\mathrm{D}(t_{\mathrm{0},l}) = f_\mathrm{D,Tx-T}+f_\mathrm{D,T-Rx} + f_\mathrm{c}\,\Delta y(t_{\mathrm{0},l}),
\end{equation}
where $c_0$ is the speed of light, $\tau_\mathrm{Tx-T}$ and $\tau_\mathrm{T-Rx}$ are the \acp{ToF} from transmitter to target and from target to receiver, and $f_\mathrm{D,Tx-T}$ and $f_\mathrm{D,T-Rx}$ are the corresponding Doppler shifts. The estimated phase of the target reflection is
\begin{equation}\label{eq:meas_phase}
    \hat{\varphi}(t_{\mathrm{0},l}) = 2\pi f_\mathrm{c}\left(\tau_\mathrm{Tx-T}+\tau_\mathrm{T-Rx}-\Delta x(t_{\mathrm{0},l})\right)+\varphi_0,
\end{equation}
where $\varphi_0$ comprises the reflection phase and the hardware contribution, which is assumed constant but drifts slowly with temperature in practice. The differential time error thus enters the phase scaled by $f_\mathrm{c}$, i.e., at the scale of the wavelength $\lambda=c_0/f_\mathrm{c}$, and $\hat{f}_\mathrm{D}=-\left[1/\left(2\pi\right)\right]\left(\mathrm{d}\hat{\varphi}/\mathrm{d}t\right)$ holds, since $\mathrm{d}\Delta x/\mathrm{d}t=\Delta y$. Their variation across consecutive periodograms can be isolated by observing a static path, e.g., the \ac{LoS} path between the \acp{gNB}.

\subsection{Intra-frame accuracy and stability}\label{subsec:short_term}

Within a frame, $\Delta y(t)\approx\Delta y(t_{\mathrm{0},l})$ holds for the considered synchronization sources, so that the differential time error can be split into a constant, a linear, and a random part, i.e.,
\begin{equation}
\Delta x(t) = \Delta x(t_{\mathrm{0},l}) + \Delta y(t_{\mathrm{0},l})\left[t-t_{\mathrm{0},l}\right] + \delta_x(t)-\delta_x(t_{\mathrm{0},l}),
\label{eq:decomp}
\end{equation}
where $\delta_x(t)$ is a zero-mean random time error. The constant part $\Delta x(t_{\mathrm{0},l})$ is a \ac{STO}, which equals the range bias in \eqref{eq:meas_range} and causes \ac{ISI} if it exceeds the \ac{CP} duration~\cite[Sec.~3.3.1]{giroto2026diss}. The linear part $\Delta y(t_{\mathrm{0},l})\left[t-t_{\mathrm{0},l}\right]$ is due to the \ac{SFO}, which causes range migration and a \ac{CFO} $f_\mathrm{c}\,\Delta y(t_{\mathrm{0},l})$ that equals the Doppler shift bias in \eqref{eq:meas_range}, both spreading target reflections, as well as \ac{ICI}~\cite[Secs.~3.3.3 and~4.1.3.1]{giroto2026diss}. The random part, i.e., the variation of $\delta_x(t)$ within the frame, is the \ac{SJ}, which causes a \ac{PN} $\phi(t,f)=2\pi f\left[\delta_x(t)-\delta_x(t_{\mathrm{0},l})\right]$, i.e., a \ac{CPE} $\phi(t,f_\mathrm{c})$ that leads to power loss and artifacts in the periodograms, and \ac{ICI}~\cite[Secs.~4.2.3 and~4.2.4]{giroto2026diss}.

\section{Results and Discussion}
\label{sec:results}

The field trials were conducted in a Nokia 5G test installation in Finland, where fixed transmit and receive beams of \acp{gNB}~\#1 and~\#2 pointing at each other created a static \ac{LoS} path of about \SI{600}{\meter}. The \ac{OFDM} signal followed numerology $\mu=1$~\cite{3GPPTS38211} with $f_\mathrm{c}=\SI{3.93}{\giga\hertz}$, $\Delta f=\SI{30}{\kilo\hertz}$, $N=3276$ subcarriers, $B=\SI{98.28}{\mega\hertz}$, $M=280$ \ac{OFDM} symbols, and a frame duration of $T_\mathrm{frame}=\SI{10}{\milli\second}$, with a subset of the \ac{OFDM} symbols used for sensing. This yields a bistatic range resolution of $\Delta R=c_0/B=\SI{3.05}{\meter}$ and a Doppler shift resolution of $1/T_\mathrm{frame}=\SI{100}{\hertz}$~\cite[Sec.~3.2]{giroto2026diss}. The \ac{LoS}-path parameters were estimated from the periodograms at \ac{gNB}~\#2. Besides the synchronization source pairs \mbox{\ac{GNSS}-\ac{GNSS}}, \mbox{\ac{PTP}-\ac{PTP}}, and \mbox{\ac{GNSS}-\ac{PTP}} at \acp{gNB}~\#1 and~\#2, the \ac{GNSS} receiver at \ac{gNB}~\#2 was intentionally misplaced to assess the dependence on the satellite visibility, yielding the pairs \emph{\mbox{\ac{GNSS}-\ac{GNSS} (mispl.)}} and \emph{\mbox{\ac{PTP}-\ac{GNSS} (mispl.)}}. The long-term acquisitions span from about \SIrange{5}{44}{h}, partly interrupted by gaps due to operational constraints. The short-term acquisitions span \SI{120}{\second}.

\subsection{Inter-frame accuracy and stability analysis}\label{subsec:meas_inter_frame}
\begin{figure}[!tb]
    \centering
        \psfrag{Relative time (h)}[c][c]{\footnotesize Relative time\,(h)}
        \psfrag{Range dev (m)}[c][c]{\footnotesize $\hat{R}-\overline{\hat{R}}$\,(m)}
        \psfrag{Doppler dev (Hz)}[c][c]{\footnotesize $\hat{f}_\mathrm{D}-\overline{\hat{f}}_\mathrm{D}$\,(Hz)}
        \psfrag{Phase dev (deg x1e4)}[c][c]{\footnotesize $\hat{\varphi}-\overline{\hat{\varphi}}$\,($10^{4}\,^{\circ}$)}

        \psfrag{0}[t][t]{\scriptsize $0$}
        \psfrag{10}[t][t]{\scriptsize $10$}
        \psfrag{20}[t][t]{\scriptsize $20$}
        \psfrag{30}[t][t]{\scriptsize $30$}
        \psfrag{40}[t][t]{\scriptsize $40$}
        \psfrag{50}[t][t]{\scriptsize $50$}
        \psfrag{60}[t][t]{\scriptsize $60$}

        \psfrag{LRA}[r][r]{\scriptsize -$10$}
        \psfrag{LRB}[r][r]{\scriptsize -$5$}
        \psfrag{LRC}[r][r]{\scriptsize $0$}
        \psfrag{LRD}[r][r]{\scriptsize $5$}
        \psfrag{LRE}[r][r]{\scriptsize $10$}

        \psfrag{LDA}[r][r]{\scriptsize -$12$}
        \psfrag{LDB}[r][r]{\scriptsize -$6$}
        \psfrag{LDC}[r][r]{\scriptsize $0$}
        \psfrag{LDD}[r][r]{\scriptsize $6$}
        \psfrag{LDE}[r][r]{\scriptsize $12$}

        \psfrag{LPA}[r][r]{\scriptsize -$6$}
        \psfrag{LPB}[r][r]{\scriptsize -$3$}
        \psfrag{LPC}[r][r]{\scriptsize $0$}
        \psfrag{LPD}[r][r]{\scriptsize $3$}
        \psfrag{LPE}[r][r]{\scriptsize $6$}
        \psfrag{Relative time (s)}[c][c]{\footnotesize Relative time\,(s)}
        \psfrag{Phase dev (deg x1e3)}[c][c]{\footnotesize $\hat{\varphi}-\overline{\hat{\varphi}}$\,($10^{3}\,^{\circ}$)}

        \psfrag{80}[t][t]{\scriptsize $80$}
        \psfrag{100}[t][t]{\scriptsize $100$}
        \psfrag{120}[t][t]{\scriptsize $120$}

        \psfrag{SRA}[r][r]{\scriptsize -$1.5$}
        \psfrag{SRB}[r][r]{\scriptsize -$0.75$}
        \psfrag{SRC}[r][r]{\scriptsize $0$}
        \psfrag{SRD}[r][r]{\scriptsize $0.75$}
        \psfrag{SRE}[r][r]{\scriptsize $1.5$}

        \psfrag{SDA}[r][r]{\scriptsize -$6$}
        \psfrag{SDB}[r][r]{\scriptsize -$3$}
        \psfrag{SDC}[r][r]{\scriptsize $0$}
        \psfrag{SDD}[r][r]{\scriptsize $3$}
        \psfrag{SDE}[r][r]{\scriptsize $6$}

        \psfrag{SPA}[r][r]{\scriptsize -$4$}
        \psfrag{SPB}[r][r]{\scriptsize -$2$}
        \psfrag{SPC}[r][r]{\scriptsize $0$}
        \psfrag{SPD}[r][r]{\scriptsize $2$}
        \psfrag{SPE}[r][r]{\scriptsize $4$}
    \subfloat[]{\includegraphics[height=2.8cm]{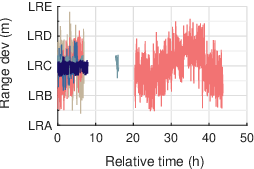}\label{fig:long_range}}
    \hspace{0.6cm}%
    \subfloat[]{\includegraphics[height=2.8cm]{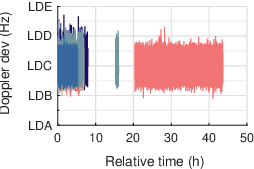}\label{fig:long_doppler}}
    \hspace{0.6cm}%
    \subfloat[]{\includegraphics[height=2.8cm]{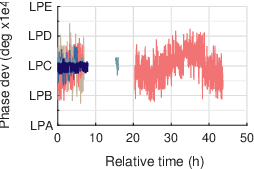}\label{fig:long_phase}}\\
    \subfloat[]{\includegraphics[height=2.8cm]{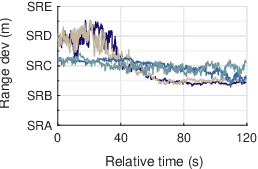}\label{fig:short_range}}
    \hspace{0.6cm}%
    \subfloat[]{\includegraphics[height=2.8cm]{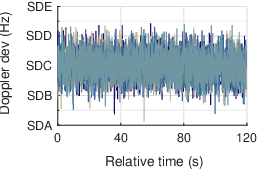}\label{fig:short_doppler}}
    \hspace{0.6cm}%
    \subfloat[]{\includegraphics[height=2.8cm]{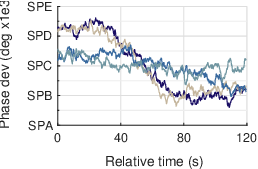}\label{fig:short_phase}}
    \caption{Deviation of the estimated \ac{LoS}-path bistatic range $\hat{R}$, Doppler shift $\hat{f}_\mathrm{D}$, and phase $\hat{\varphi}$ (left to right) from their means $\overline{\hat{R}}$, $\overline{\hat{f}}_\mathrm{D}$, and $\overline{\hat{\varphi}}$ over (a)--(c) the long-term and (d)--(f) the short-term acquisitions for GNSS-GNSS ({\color[rgb]{0.1035,0.0478,0.3935}\textbf{\rule[0.5ex]{1.25em}{1.25pt}}}), PTP-PTP ({\color[rgb]{0.4353,0.5885,0.6295}\textbf{\rule[0.5ex]{1.25em}{1.25pt}}}), GNSS-PTP ({\color[rgb]{0.2139,0.4082,0.6161}\textbf{\rule[0.5ex]{1.25em}{1.25pt}}}), GNSS-GNSS (mispl.) ({\color[rgb]{0.95,0.45,0.45}\textbf{\rule[0.5ex]{1.25em}{1.25pt}}}, long term only), and PTP-GNSS (mispl.) ({\color[rgb]{0.7717,0.7050,0.6068}\textbf{\rule[0.5ex]{1.25em}{1.25pt}}}).}
    \label{fig:meas_long_term}
\end{figure}
\begin{table}[!tb]
    \footnotesize
    \renewcommand{\arraystretch}{1.1}
    \arrayrulecolor[HTML]{708090}
    \setlength{\arrayrulewidth}{.1mm}
    \setlength{\tabcolsep}{4pt}
    \centering
    \caption{Accuracy and Stability of the Bistatic Range, Phase, and Doppler Shift}
    \label{tab:meas_params}
    \begin{tabular}{|c|c|c|c|c|c|c|c|c|c|c|}
        \hhline{|===========|}
        \multirow{4}{*}{\shortstack{\textbf{Sync. source}\\\textbf{pair}}} & \multicolumn{2}{c|}{\textbf{Accuracy}} & \multicolumn{5}{c|}{\textbf{Long-term stability}} & \multicolumn{3}{c|}{\textbf{Short-term stability}}\\ \hhline{|~|--|-----|---|}
         & \multicolumn{2}{c|}{Bias} & \multicolumn{3}{c|}{Residual std. dev.} & \multicolumn{2}{c|}{Drift} & \multicolumn{3}{c|}{Residual std. dev.}\\ \hhline{|~|--|---|--|---|}
         & $R$ & $f_\mathrm{D}$ & $\sigma_R$ & $\sigma_\varphi$ & $\sigma_{f_\mathrm{D}}$ & $\mathrm{d}R/\mathrm{d}t$ & $A_R$ & $\sigma_R$ & $\sigma_\varphi$ & $\sigma_{f_\mathrm{D}}$\\
         & (m) & (Hz) & (m) & ($10^3\,^{\circ}$) & (Hz) & (m/h) & (m) & (m) & ($10^3\,^{\circ}$) & (Hz)\\ \hhline{|===========|}
        GNSS-GNSS          & $-6.76$ & $0.04$ & $0.70$ & $3.3$ & $1.14$ & $0.06$ & -- & $0.25$ & $0.76$ & $1.15$\\ \hline
        PTP-PTP            & $-5.58$ & $0.05$ & $0.60$ & $2.8$ & $1.14$ & $0.02$ & -- & $0.09$ & $0.35$ & $1.13$\\ \hline
        GNSS-PTP           & $-7.61$ & $-0.05$ & $1.82$ & $8.6$ & $1.12$ & $0.35$ & -- & $0.08$ & $0.39$ & $1.15$\\ \hline
        GNSS-GNSS (mispl.) & $15.90$ & $-0.01$ & $1.88$ & $8.9$ & $1.27$ & $-0.02$ & $2.6$ & $0.25$* & $0.76$* & $1.15$*\\ \hline
        PTP-GNSS (mispl.)  & $23.84$ & $-0.05$ & $2.65$ & $12.5$ & $1.29$ & $-0.18$ & -- & $0.23$ & $0.84$ & $1.16$\\
        \hhline{|===========|}
    \end{tabular}
    \par\vspace{2pt}
    {\footnotesize *Values of GNSS-GNSS, as both behaved alike in the short term.}
\end{table}

\paragraph{Long-term results.}\label{subsubsec:meas_long_term}
Figs.~\ref{fig:long_range}--\ref{fig:long_phase} show the long-term results. The bistatic range bias is the difference between the mean estimated bistatic range and the known \ac{LoS} path length, and the Doppler shift bias is the mean estimated Doppler shift. As listed in Table~\ref{tab:meas_params}, the pairs without a misplaced \ac{GNSS} receiver yield comparable range biases between \SI{-7.61}{\meter} and \SI{-5.58}{\meter}, whereas the remaining pairs yield up to \SI{23.84}{\meter}. As these biases are stable, they can be corrected based on the known \ac{LoS} path length. The Doppler shift bias is at most \SI{0.05}{\hertz} in magnitude for all pairs, i.e., negligible compared to the Doppler shift resolution, and dominated by the estimation accuracy rather than by the synchronization. The long-term differential time error is modeled as
\begin{equation}\label{eq:lt_model}
    \Delta x(t) = \Delta x_0 + \Delta\bar{y}\,t + A_\Delta\sin\left(2\pi t/T_\Delta+\theta_\Delta\right) + \delta_x(t),
\end{equation}
where $\Delta x_0$ is a constant offset, $\Delta\bar{y}$ the mean differential fractional frequency error, $A_\Delta$, $T_\Delta=\SI{24}{h}$, and $\theta_\Delta$ the amplitude, period, and initial phase of a periodic term reported for \ac{GNSS}-disciplined clocks~\cite{nie2018}, and $\delta_x(t)$ the random wander from \eqref{eq:decomp}. The resulting bistatic range drift rate $\mathrm{d}R/\mathrm{d}t=-c_0\Delta\bar{y}$ is fitted over each acquisition and the oscillation amplitude $A_R=c_0A_\Delta$ only over \mbox{\ac{GNSS}-\ac{GNSS} (mispl.)}, the only acquisition longer than $T_\Delta$. The residual standard deviations $\sigma_R$, $\sigma_\varphi$, and $\sigma_{f_\mathrm{D}}$ are computed over the first \SI{5}{h}. The \mbox{\ac{GNSS}-\ac{GNSS}} and \mbox{\ac{PTP}-\ac{PTP}} pairs yield the best range stability, whereas \mbox{\ac{GNSS}-\ac{PTP}} and both misplaced pairs show clearly higher $\sigma_R$, for \mbox{\ac{GNSS}-\ac{PTP}} due to a slow wander of several meters over tens of minutes, which also dominates $\mathrm{d}R/\mathrm{d}t$ of both pairs with mixed sources. \mbox{\ac{GNSS}-\ac{GNSS} (mispl.)} additionally exhibits an oscillation with $A_R=\SI{2.6}{\meter}$. The long-term phase is derived from the range via \eqref{eq:meas_phase}.

\paragraph{Short-term results.}\label{subsubsec:meas_short_term}
Figs.~\ref{fig:short_range}--\ref{fig:short_phase} show a representative short-term acquisition, where \mbox{\ac{GNSS}-\ac{GNSS} (mispl.)} is omitted, as it behaved like \mbox{\ac{GNSS}-\ac{GNSS}}. Here, $\sigma_R$ and $\sigma_\varphi$ are computed around a linear trend and $\sigma_{f_\mathrm{D}}$ around the mean. The phase $\hat{\varphi}$ is estimated directly from the \ac{LoS}-path peak. The \mbox{\ac{PTP}-\ac{PTP}} and \mbox{\ac{GNSS}-\ac{PTP}} pairs yield $\sigma_R$ below \SI{0.1}{\meter} and the pairs with a \ac{GNSS}-disciplined \ac{gNB}~\#2 about \SI{0.25}{\meter}, i.e., far below $\Delta R$, while $\sigma_{f_\mathrm{D}}$ is about \SI{1.15}{\hertz} for all pairs. The phase, in contrast, drifts over the acquisition for all pairs, with $\sigma_\varphi$ between $350^{\circ}$ and $840^{\circ}$, i.e., one to more than two carrier phase cycles.

\paragraph{Dependence on the observation time.}\label{subsubsec:meas_p2p}
\begin{table}[!tb]
    \footnotesize
    \renewcommand{\arraystretch}{1.1}
    \arrayrulecolor[HTML]{708090}
    \setlength{\arrayrulewidth}{.1mm}
    \setlength{\tabcolsep}{3pt}
    \centering
    \caption{Time Until the Peak-to-Peak Variation Exceeds Given Thresholds}
    \label{tab:p2p_thr}
    \sbox0{%
    \begin{tabular}{|c|c|c|c|c|c|c|c|c|c|c|c|c|}
        \hhline{|=============|}
        \multirow{2}{*}{\shortstack{\textbf{Sync. source}\\\textbf{pair}}} & \multicolumn{4}{c|}{\textbf{Bistatic range} $R$} & \multicolumn{4}{c|}{\textbf{Doppler shift} $f_\mathrm{D}$$^\dagger$} & \multicolumn{4}{c|}{\textbf{Phase} $\varphi$}\\ \hhline{|~|------------|}
         & 0.3\,m & 1\,m & 5\,m & 10\,m & 1\,Hz & 5\,Hz & 10\,Hz & 15\,Hz & $10^{\circ}$ & $90^{\circ}$ & $180^{\circ}$ & $360^{\circ}$\\ \hhline{|=============|}
        GNSS-GNSS & 0.87\,s & 15\,s & $>$7.3\,h & $>$7.3\,h & $\leq$0.1\,s & 0.88\,s & 39\,s & 38\,min & $\leq$10\,ms & 84\,ms & 0.20\,s & 0.62\,s\\ \hline
        PTP-PTP & 0.93\,s & 26\,s & $>$3.5\,h & $>$3.5\,h & $\leq$0.1\,s & 0.80\,s & 53\,s & $>$3.5\,h & $\leq$10\,ms & 85\,ms & 0.20\,s & 0.55\,s\\ \hline
        GNSS-PTP & 2.9\,s & 28\,s & 10\,min & $>$3.6\,h & $\leq$0.1\,s & 0.98\,s & 14\,min & $>$3.6\,h & $\leq$10\,ms & 82\,ms & 0.19\,s & 0.57\,s\\ \hline
        GNSS-GNSS (mispl.) & 1.2\,s & 5.1\,s & 77\,s & 14\,min & $\leq$0.1\,s & 0.96\,s & 2\,min & 1.3\,h & $\leq$10\,ms* & 84\,ms* & 0.20\,s* & 0.62\,s*\\ \hline
        PTP-GNSS (mispl.) & 1.2\,s & 5.0\,s & 73\,s & 7\,min & $\leq$0.1\,s & 0.96\,s & 4\,min & $>$6.4\,h & $\leq$10\,ms & 83\,ms & 0.20\,s & 0.55\,s\\
        \hhline{|=============|}
    \end{tabular}}
    \ifdim\wd0>\textwidth\resizebox{\textwidth}{!}{\usebox0}\else\usebox0\fi
    \par\vspace{2pt}
    \parbox{\textwidth}{\footnotesize Entries: smallest $\tau$ for which the 95th percentile of the peak-to-peak variation within windows of length~$\tau$ exceeds the threshold. $R$, $f_\mathrm{D}$: long-term acquisitions ($\tau\geq\SI{0.1}{\second}$). $\varphi$: short-term acquisitions ($\tau\geq\SI{10}{\milli\second}$). $>$: not exceeded within the longest evaluable window. *Values of GNSS-GNSS. $^\dagger$Dominated by the Doppler estimation noise.}
    \vspace{-0.25cm}
\end{table}

The dependence of the stability on the observation time is assessed via the peak-to-peak variation within windows of length~$\tau$, which, unlike the standard deviations, includes the trend. Table~\ref{tab:p2p_thr} lists the time until its 95th percentile exceeds given thresholds. The range variation exceeds \SI{1}{\meter} after \SIrange{15}{28}{\second} for the pairs with \ac{PTP}-only sources or properly placed \ac{GNSS} receivers, but already after about \SI{5}{\second} for the misplaced pairs, which also exceed \SI{5}{\meter} after less than \SI{80}{\second} and \SI{10}{\meter} after \SIrange{7}{14}{\minute} due to their larger wander. In contrast, \mbox{\ac{GNSS}-\ac{GNSS}} and \mbox{\ac{PTP}-\ac{PTP}} do not exceed \SI{5}{\meter} within up to \SI{7.3}{h}, and \mbox{\ac{GNSS}-\ac{PTP}} does not exceed \SI{10}{\meter}. The Doppler shift variation is dominated by the estimation noise, as indicated by the nearly identical times for all pairs. The phase, however, exceeds $90^{\circ}$ after about \SI{85}{\milli\second} and one carrier phase cycle after \SIrange{0.55}{0.62}{\second}, regardless of the synchronization source.

\subsection{Intra-frame accuracy and stability analysis}\label{subsec:meas_intra_frame}

The intra-frame effects from Section~\ref{subsec:short_term} are assessed from the short-term acquisitions, where $\Delta x(t_{\mathrm{0},l})=-\hat{\varphi}(t_{\mathrm{0},l})/\left(2\pi f_\mathrm{c}\right)$ up to a constant according to \eqref{eq:meas_phase}, sampled every $T_\mathrm{frame}$. The \ac{STO}, i.e., the range bias of at most \SI{23.84}{\meter} or \SI{80}{\nano\second}, shifts the delays of all paths equally and consumes only about \SI{3}{\percent} of the \ac{CP} duration of \SI{2.34}{\micro\second}, so that its \ac{ISI} is negligible. The \ac{SFO}, obtained from the slope of a linear fit of $\Delta x(t_{\mathrm{0},l})$, is at most $0.04$~\ac{ppb}, which yields a delay drift below \SI{1}{\pico\second} per frame and a \ac{CFO} of at most \SI{0.16}{\hertz}. Its \ac{ICI} level $\left(\pi f_\mathrm{c}\,\Delta y/\Delta f\right)^2/3\approx\SI{-100}{dB}$~\cite[Sec.~4.1.2]{giroto2026diss} drops below \SI{-135}{dB} after the processing gain, which is at least $10\log_{10}N\approx\SI{35}{dB}$ for a single sensing symbol. The \ac{SJ}, quantified by the \ac{TDEV} $\sigma_{\delta_x}$ at $T_\mathrm{frame}$~\cite{itug810}, is at most \SI{1}{\pico\second}, an upper bound including the estimation noise of the cropped periodograms recorded due to data storage constraints. The resulting \ac{CPE} has an \ac{RMS} value of $2\pi f_\mathrm{c}\,\sigma_{\delta_x}\leq1.41^{\circ}$~\cite[Sec.~3.4.5.4]{giroto2026diss}. The synchronization therefore does not limit the intra-frame accuracy and stability for any pair.

\section{Conclusion}\label{sec:conclusion}

The presented field trials show that reference-based synchronization with \ac{GNSS}- and \ac{PTP}-disciplined clocks yields sub-Hz frequency accuracy for all pairs, with Doppler shift biases of at most \SI{0.05}{\hertz} and negligible intra-frame impairments. The time synchronization is sufficient for most applications with \ac{PTP} sources or properly placed \ac{GNSS} receivers, as the range biases are stable and correctable and the range variation remains below \SI{10}{\meter} over several hours, and even below \SI{5}{\meter} for \mbox{\ac{GNSS}-\ac{GNSS}} and \mbox{\ac{PTP}-\ac{PTP}}. The phase drifts by one carrier phase cycle within about \SI{0.6}{\second} for all pairs. Coherent processing of multiple frames, e.g., for drone detection~\cite{pinto2026}, should therefore account for this drift to mitigate performance losses. This can be done by limiting the coherent processing interval or by compensating the drift, e.g., by periodic over-the-air fine synchronization based on the reference path, which also corrects the range drift.

\vsp{1em}
\bibliographystyle{IEEEtran}
\bibliography{./References/references}

\begin{thebibliography}{10}
\providecommand{\url}[1]{#1}
\csname url@samestyle\endcsname
\providecommand{\newblock}{\relax}
\providecommand{\bibinfo}[2]{#2}
\providecommand{\BIBentrySTDinterwordspacing}{\spaceskip=0pt\relax}
\providecommand{\BIBentryALTinterwordstretchfactor}{4}
\providecommand{\BIBentryALTinterwordspacing}{\spaceskip=\fontdimen2\font plus
\BIBentryALTinterwordstretchfactor\fontdimen3\font minus
  \fontdimen4\font\relax}
\providecommand{\BIBforeignlanguage}[2]{{%
\expandafter\ifx\csname l@#1\endcsname\relax
\typeout{** WARNING: IEEEtran.bst: No hyphenation pattern has been}%
\typeout{** loaded for the language `#1'. Using the pattern for}%
\typeout{** the default language instead.}%
\else
\language=\csname l@#1\endcsname
\fi
#2}}
\providecommand{\BIBdecl}{\relax}
\BIBdecl

\bibitem{barneto2019}
C.~{Baquero Barneto et al.}, ``Full-duplex {OFDM} radar with {LTE} and {5G NR}
  waveforms: Challenges, solutions, and measurements,'' \emph{IEEE Trans.
  Microw. Theory Tech.}, vol.~67, no.~10, pp. 4042--4054, Oct. 2019.

\bibitem{griffiths2003}
H.~D. Griffiths, ``From a different perspective: Principles, practice and
  potential of bistatic radar,'' in \emph{Proc. Int. Conf. Radar}, Adelaide,
  Australia, Sept. 2003, pp. 1--7.

\bibitem{giroto2026diss}
L.~{Giroto de Oliveira}, ``System design and signal processing for integrated
  sensing and communications,'' Doctoral dissertation, Karlsruhe Institute of
  Technology (KIT), Karlsruhe, Germany, 2026.

\bibitem{thomae2026}
R.~Thom\"a \emph{et~al.}, ``Distributed multisensor {ISAC},'' \emph{npj
  Wireless Technol.}, vol.~2, no.~22, pp. 1--29, May 2026.

\bibitem{felix2026}
A.~Felix, M.~Henninger, L.~Giroto, M.~Bauhofer, S.~{ten Brink}, and
  S.~Mandelli, ``{BASIIS}: Bistatic angular sampling and interpolation for
  {ISAC} setups,'' \emph{arXiv:2606.17718}, Jun. 2026.

\bibitem{pinto2026}
E.~T.~R. Pinto, M.~Henninger, L.~Giroto, M.~Juntti, and S.~Mandelli, ``{6G}
  {ISAC} drone detection: Signal processing and experimental validation at
  {FR1},'' \emph{arXiv:2611.05052}, Nov. 2026.

\bibitem{ieee1588v2}
{IEEE}, ``{IEEE} standard for a precision clock synchronization protocol for
  networked measurement and control systems,'' IEEE, IEEE Std 1588-2008, 2008.

\bibitem{3GPPTS38211}
{3rd Generation Partnership Project (3GPP)}, ``{Physical channels and
  modulation},'' {TS} 38.211, Jul. 2023, version 17.5.0.

\bibitem{itug810}
{ITU-T}, ``Definitions and terminology for synchronization networks,''
  International Telecommunication Union, Recommendation G.810, 1996.

\bibitem{nie2018}
Z.~{Nie et al.}, ``An approach to {GPS} clock prediction for real-time {PPP}
  during outages of {RTS} stream,'' \emph{GPS Solut.}, vol.~22, no.~1, p.~14,
  2018.

\end{thebibliography}

\end{document}